\documentclass[aps,prl,reprint,superscriptaddress,longbibliography,nofootinbib,floatfix]{revtex4-2}

\usepackage{amsmath,amssymb,amsthm,bm}
\usepackage{graphicx}
\usepackage{xcolor}
\usepackage{booktabs}
\usepackage[colorlinks=true,allcolors=blue!55!black]{hyperref}

\newcommand{\kB}{k_{\mathrm{B}}}
\newcommand{\dd}{\mathrm{d}}
\newcommand{\Acon}{\mathcal{A}}
\newcommand{\bg}{\mathbf{g}}
\newcommand{\bb}{\mathbf{b}}
\newcommand{\be}{\mathbf{e}}

\begin{document}

\title{Dislocations as Sources of Dissipation in Lattice-Biased Stochastic Systems}

\author{Alvan Hunt}
\affiliation{Independent researcher, Dublin, Ireland}

\date{\today}

\begin{abstract}
For random walkers whose hopping bias is fixed by the lattice itself, as for fuel-driven motors on polar tracks or particles in driven ratchet lattices, the positional dynamics on a perfect lattice with reflecting boundaries obeys detailed balance: the bias only piles probability up against one edge. We show that an edge dislocation breaks detailed balance whenever the bias $\bg$ has a component along its Burgers vector $\bb$. The curvature of the rate connection equals the bias paired with the lattice torsion, so a loop winding once around the core carries affinity $2\bg\cdot\bb$. In vector form the same identity states that the walker's crystal-frame displacement drifts along $\bb$, by one Burgers vector per winding, while its position stays bounded. In linear response the entropy production is exactly the electrostatic energy of point charges $2\bg\cdot\bb_k$ at the cores, computed with the Green's function of the dual lattice. At fixed walker density, the linear-response entropy production grows logarithmically with sample size for a single dislocation and with core separation for a neutral pair. We prove both logarithmic coefficients and estimate the core constant numerically. At stronger bias, walkers accumulate near the downstream edge, reducing occupation at an upstream core. The logarithm and the interactions between dislocations are then screened at the length $1/g$, and in large samples the entropy production peaks near $g\ell\simeq1.4$, where $\ell$ is the distance from the core to the downstream edge. In the lattices tested at optimal bias, the time required to estimate the circulation is within 5\% of the thermodynamic uncertainty bound. We test estimators for the loop affinity and circulation on simulated trajectories.
\end{abstract}

\maketitle

\emph{Introduction.} For the hopping dynamics considered here, detailed balance holds if and only if every cycle affinity vanishes~\cite{Kolmogorov1936,Schnakenberg1976}, and the affinities are the holonomies of a gauge connection built from the transition rates~\cite{Polettini2012}. A uniform bias on a lattice, the stochastic version of the Hatano-Nelson model~\cite{Hatano1996}, therefore has zero stationary entropy production on an open sample with reflecting boundaries. Its connection is a pure gradient, and the bias only accumulates probability at one boundary, the stochastic skin effect~\cite{Sawada2024}.

In non-Hermitian tight-binding and wave systems, dislocations bind skin modes~\cite{Schindler2021,Bhargava2021,Panigrahi2022}, as observed in acoustic lattices~\cite{Wu2025,Zhong2026}. In the weak-index models studied there, the relevant Burgers vectors are transverse to the nonreciprocal hopping [the criterion is $\hat z\cdot(\bb\times\bm\nu)\neq0$, with $\bm\nu$ the weak winding vector], so that nonreciprocal chains terminate at the core~\cite{Schindler2021,Bhargava2021}. Here we compute stationary cycle affinities and entropy production for a hopping model whose bias is attached to the crystal bonds. The criterion we find is different: a dislocation dissipates when $\bg\cdot\bb\neq0$, that is, when its Burgers vector has a component \emph{along} the bias. This is the configuration the spectral criterion classifies as trivial; the removed-column dislocation of Fig.~\ref{fig:field} is treated as such in the Supplemental Material of Ref.~\cite{Bhargava2021}. Earlier work on hopping transport in defected crystals concerned unbiased diffusion~\cite{ChenDeem2003}, and energy loss by \emph{moving} dislocations, central to plasticity, is a different problem from the fixed defects considered here.

\emph{Model and the torsion-affinity identity.} Consider a walker on a planar lattice graph obtained from the square lattice by inserting edge dislocations, with reflecting boundaries. Each oriented bond $b=(s\to t)$ carries its crystal label $\be_b\in\{\pm\hat x,\pm\hat y\}$, defined in the material frame and independent of the bond's position in the laboratory. The bias is attached to the lattice:
\begin{equation}
W_{ts}=\Gamma e^{\bg\cdot\be_b},\qquad W_{st}=\Gamma e^{-\bg\cdot\be_b}.
\label{eq:rates}
\end{equation}
We denote by $\sigma$ the stationary entropy-production rate of this Markov dynamics, $\sigma=\kB\sum_bJ_b\ln(W_{ts}\pi_s/W_{st}\pi_t)$ with $J_b=W_{ts}\pi_s-W_{st}\pi_t$~\cite{Schnakenberg1976}. For physical walkers it is a lower bound on the total dissipation, which also includes the cost of maintaining the bias by fuel, feedback or driving.

The thermodynamic connection~\cite{Polettini2012} is $\Acon_b=\ln(W_{ts}/W_{st})=2\bg\cdot\be_b=2g_ae^a(b)$, the bias paired with the crystal co-frame. Around a face $f$,
\begin{equation}
(\dd\Acon)_f=\sum_{b\in\partial f}\Acon_b=2\bg\cdot\bb_f,\qquad \bb_f=\sum_{b\in\partial f}\be_b ,
\label{eq:curv}
\end{equation}
where $\bb_f$ is the face's Burgers vector, the discrete torsion~\cite{Bilby1955,Katanaev1992}. It vanishes for ordinary squares and equals $\bb_k$ for the pentagonal core of dislocation $k$. Thus $\dd\Acon=2g_aT^a$: \emph{the thermodynamic curvature is the bias paired with the torsion.} Since the cycle space of a planar graph is spanned by its faces, Kolmogorov's criterion gives an exact statement, valid at any bias strength: detailed balance holds if and only if $\bg\cdot\bb_k=0$ for every dislocation. Otherwise a loop winding once around core $k$ and no other carries affinity $q_k\equiv2\bg\cdot\bb_k$, a general loop carries $\sum_kn_kq_k$ with winding numbers $n_k$, and $\sigma>0$. A second exact identity follows from $\sigma=\kB\sum_bJ_b\Acon_b$ and stationarity. Choosing the gauge $\Acon\to\Acon-\dd(2\bg\cdot\bm x)$, in which the connection lives only on a cut running from each core to the boundary,
\begin{equation}
\sigma=\kB\sum_kq_kI_k ,
\label{eq:sigmaI}
\end{equation}
where $I_k$ is the stationary probability current through the cut of core $k$. Equation~\eqref{eq:sigmaI} is a global identity: the bond-resolved entropy production is spread over the sample, with the current field of Fig.~\ref{fig:field}, but its total is fixed by the circulations.

\emph{Crystal-frame drift.} Equation~\eqref{eq:sigmaI} is one component of a vector identity. Let $\bm\xi$ be the walker's crystal-frame displacement, the sum of the labels of the bonds it has crossed. Its mean velocity is
\begin{equation}
\mathbf V\equiv\sum_bJ_b\,\be_b=\sum_k\bb_kI_k,\qquad \sigma=2\kB\,\bg\cdot\mathbf V,
\label{eq:drift}
\end{equation}
with $I_k$ counted counterclockwise. The first equality holds for any rates: stationarity gives $\sum_bJ_b(\dd\bm x)_b=0$, where $(\dd\bm x)_b$ is the laboratory displacement of bond $b$, and a bond that crosses the cut of core $k$ clockwise has $\be_b=(\dd\bm x)_b-\bb_k$. Along each trajectory $\bm\xi(t)=\bm x(t)-\bm x(0)+\sum_k\bb_kN_k(t)$, where $N_k\in\mathbb{Z}$ is the net number of counterclockwise crossings of cut $k$. A confined walker therefore drifts without bound in the crystal frame, one Burgers vector per winding. For a single dislocation $\mathbf V$ is exactly parallel to $\bb$ at any bias strength and direction; the bias sets only $I$ (SM, Sec.~S5).

On a perfect lattice the stationary state is $\pi\propto e^{2\bg\cdot\bm x}$ with no current. A dislocation makes the lattice coordinate multivalued by $\bb$, so no global potential exists: the core loop plays the role of the single cycle of a Hatano-Nelson ring, embedded in an open sample. A uniform \emph{physical} force behaves differently. Its bias follows laboratory displacements, which close around every loop, so it produces no affinity at a dislocation. The material-frame character of the bias is essential, and it provides the key experimental control.

\begin{figure}[t]
\centering
\includegraphics[width=\columnwidth]{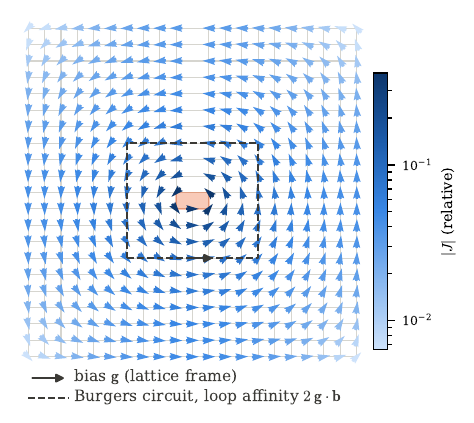}
\caption{\label{fig:field}Stationary current around an edge dislocation (shaded pentagon) for bias $\bg$ along the lattice $x$ axis. Arrows give the direction of the site-averaged current and their shade its magnitude (logarithmic scale). A loop winding once around the core carries affinity $2\bg\cdot\bb$; loops that do not enclose it carry none.}
\end{figure}

\emph{Weak bias: electrostatics of dislocations.} Consider $N_w$ independent walkers at mean density $\rho=N_w/|V|$, write their mean occupation as $N_w\pi_v=\rho(1+\psi_v)$, and let $\sigma$ be their total entropy production. To first order in $g$ the bond currents are $J_b=\Gamma\rho(\Acon_b-(\dd\psi)_b)$; stationarity makes $H=\Acon-\dd\psi$ the projection of $\Acon$ onto the cycle space; and $\sigma=\Gamma\rho\kB\|H\|^2$. On a planar graph the cycle space is spanned by face boundaries, so mesh analysis~\cite{DoyleSnell1984} gives, on any finite graph,
\begin{equation}
\sigma=\Gamma\rho\kB\sum_{k,l}q_k\,G(c_k,c_l)\,q_l+O(g^3),
\label{eq:coulomb}
\end{equation}
where $G$ is the Green's function of the dual-lattice Laplacian with the outer face grounded and $c_k$ is the core face [Supplemental Material (SM), Sec.~S1]. In linear response the entropy production is thus the electrostatic energy of scalar point charges $q_k=2\bg\cdot\bb_k$ placed at the cores. Only the component of $\bb$ along the bias contributes, in contrast with the vectorial elastic interactions of dislocations.

The drift resolves this quadratic form into a tensor. With $I_k=\Gamma\rho\sum_lG(c_k,c_l)\,q_l+O(g^2)$, Eq.~\eqref{eq:drift} gives $\mathbf V=M\bg+O(g^2)$, where
\begin{equation}
M=2\Gamma\rho\sum_{k,l}\bb_k\,G(c_k,c_l)\,\bb_l^{\mathsf T}.
\label{eq:mobility}
\end{equation}
The tensor $M$ is symmetric, as Onsager reciprocity requires~\cite{Onsager1931}, and its rank is the number of linearly independent Burgers vectors. With one dislocation the walker drifts only along $\bb$. With two, and $\bb_1\perp\bb_2$, a bias along $\bb_1$ alone drives drift along $\bb_2$, through $G(c_1,c_2)$.

\begin{figure*}[t]
\centering
\includegraphics[width=0.92\textwidth]{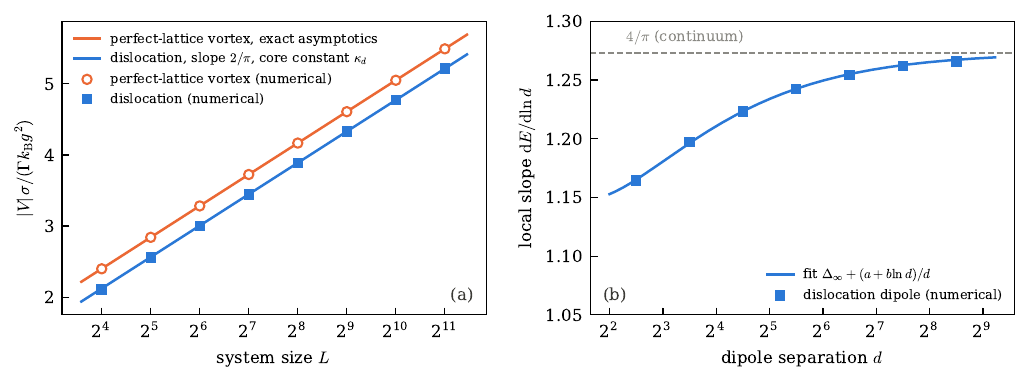}
\caption{\label{fig:scaling}Weak bias. (a) Linear-response entropy production of one walker, $|V|\sigma/(\Gamma\kB g^2)$, for a single defect at the center of an $L\times L$ sample. Open circles: perfect-lattice plaquette vortex, compared with exact lattice asymptotics (no free parameters). Squares: edge dislocation, compared with Eq.~\eqref{eq:single}. (b) Local slope of the dipole entropy production against $\ln d$, corrected for finite size. It approaches $4/\pi$ from below, as Eq.~\eqref{eq:dipole} predicts.}
\end{figure*}

For one dislocation whose core stays at least a fixed fraction of $L$ from the boundary, $G(c,c)=(2\pi)^{-1}\ln L+O(1)$. We prove this in the SM (Sec.~S1) by bounding the effective resistance between the core face and the grounded exterior of the dual network from below with Dirichlet's principle and from above with Thomson's principle~\cite{DoyleSnell1984}. The numerics support the sharper form suggested by the asymptotics of the lattice Green's function on $\mathbb{Z}^2$~\cite{LawlerLimic2010,KozmaSchreiber2004},
\begin{equation}
\sigma=\Gamma\rho\kB\,q^2\Big[\frac{1}{2\pi}\ln R_D(c)+\kappa_d+o(1)\Big]\quad(L\to\infty),
\label{eq:single}
\end{equation}
where $R_D(c)$ is the conformal radius of the sample at the core ($R_D=4\sqrt\pi L/\Gamma(1/4)^2\simeq0.539L$ at the center of an $L\times L$ square). Equation~\eqref{eq:single} describes the coefficient of $g^2$ in Eq.~\eqref{eq:coulomb}: the limit $g\to0$ is taken first, at fixed $L$, and at fixed $g$ the strong-bias regime below takes over for $gL\gtrsim1$. For a single walker $\rho=1/|V|$, so Fig.~\ref{fig:scaling} plots $|V|\sigma$. Its proved coefficient of $\ln L$ is $(q/g)^2/2\pi=2/\pi=0.63662$ for $\bg\parallel\bb$ with $|\bb|=1$ ($q=2g$); the numerical slope between $L=1024$ and $2048$ is $0.63674$. The proof bounds the remainder but does not show that it converges, so the core constant is numerical: for the pentagonal core of Fig.~\ref{fig:field}, $\kappa_d=0.18794(1)$, from an extrapolation in $1/L$ of the difference to a perfect-lattice control; the exact value for a vortex on one plaquette of the perfect lattice is $\kappa_0=(\gamma+\tfrac32\ln2)/2\pi=0.25734$ [Fig.~\ref{fig:scaling}(a)]. At fixed density a dislocation's entropy production therefore grows with sample size as its elastic energy does, $\propto\ln(R/r_0)$, with $(2\bg\cdot\bb)^2$ in place of $b^2$. The numerical results are consistent with the core position entering the finite part through the conformal radius $R_D$; moving the core from the center to $L/16$ from an edge lowers $\sigma$ by $22\%$.

For a dipole ($q_1=-q_2=q$, separation $d$, with $1\ll d\ll L$),
\begin{equation}
\sigma=\Gamma\rho\kB\,q^2\Big[\frac1\pi\ln d+2\kappa_d+\frac{a'+b'\ln d}{d}+\dots\Big],
\label{eq:dipole}
\end{equation}
with $a'=0.084(2)$ and $b'=0.093(2)$ from a fit over $4\le d\le256$. Here $\sigma/(\Gamma\rho\kB q^2)$ is the effective resistance $R_{\rm pair}=G(c_+,c_+)+G(c_-,c_-)-2G(c_+,c_-)$ between the two cores, and we prove (SM, Sec.~S1) that $R_{\rm pair}=\pi^{-1}\ln d+O(1)$ whenever each core lies at least $d/3+2$ from the boundary. The coefficient $1/\pi$, or $4/\pi$ for $|V|\sigma/(\Gamma\kB g^2)$ with $q=2g$, is therefore exact. A loop enclosing both cores carries no affinity, while a loop around either core carries $\pm q$; the far fields of the two charges cancel, so the logarithm involves $d$ rather than $L$. The rest of Eq.~\eqref{eq:dipole} is numerical. Its constant agrees with twice the single-core value: a fit with the offset left free reproduces $2\kappa_d$ to within $4\times10^{-4}$ (SM, Sec.~S3). The $(a'+b'\ln d)/d$ form is empirical: its maximal residual is a third of that of a pure power law, which gives an offset inconsistent with $2\kappa_d$. The finite-$d$ slopes approach $4/\pi$ slowly [Fig.~\ref{fig:scaling}(b)].

\begin{figure*}[t]
\centering
\includegraphics[width=0.92\textwidth]{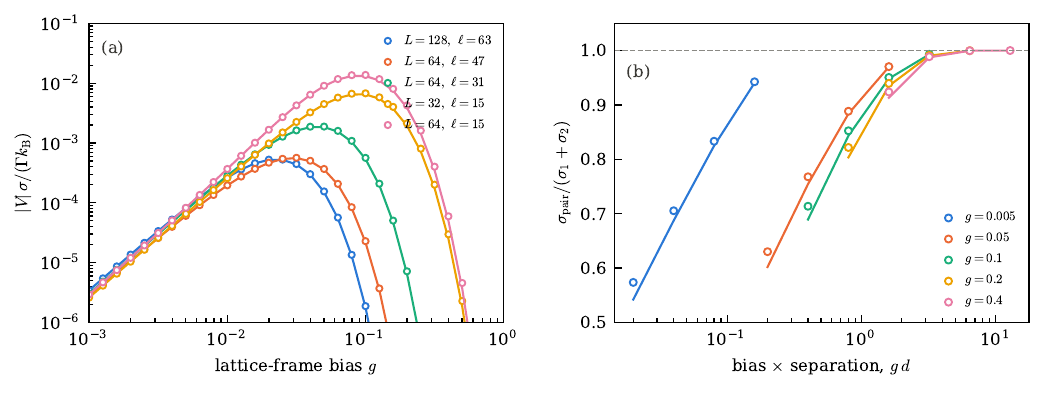}
\caption{\label{fig:strong}Strong bias. (a) Entropy production at unit density versus bias for five geometries. Points are exact stationary solutions; lines are Eq.~\eqref{eq:strong} with $c=1$, $\kappa_d$ from weak bias, and no fit to these data. The rise ($\propto g^2$) and fall ($\propto g^3e^{-2g\ell}$) peak near $g\ell\simeq1.4$. (b) Entropy production of a dislocation pair relative to two isolated dislocations, versus bias times separation. Points: exact; lines: screened theory (SM). Interactions are screened at the length $1/g$.}
\end{figure*}

\emph{Strong bias: starvation and screening.} For $gL\gtrsim1$ the stationary density piles up within a distance of order $1/g$ of the edge the bias points toward. The core sits where the density is exponentially small, so the expansion about a uniform state fails. We expand instead about the exact skin state $\pi_0=e^{2\bg\cdot\bm x}/Z_0$ of the perfect lattice, keeping the local affinity small but $gL$ arbitrary. The dual problem then has bond resistances $\propto e^{-2gx}$. On the perfect-lattice part, the substitution $s=e^{gx}\chi$ maps it exactly onto the screened Laplacian $-\Delta+m^2$, with $m^2=2(\cosh g-1)\simeq g^2$; the bridged half-column adds a local correction (SM, Sec.~S2). Neglecting that correction gives
\begin{equation}
\sigma\simeq c(g)\,\Gamma\kB\,q^2\,\pi_0(x_c)\,G_m(c,c)\quad\text{(per walker)}
\label{eq:strong}
\end{equation}
with $c=1$, where $\pi_0(x_c)$ is the skin density at the core and $G_m$ is the screened Dirichlet Green's function, carrying the weak-bias core constant. Equation~\eqref{eq:strong} reduces to Eq.~\eqref{eq:single} as $g\to0$. In the bulk-screened regime $G_m\to(2\pi)^{-1}\ln(C/g)$, with $C=2e^{2\pi\kappa_d-\gamma}\simeq3.66$: the bias replaces the system size in the logarithm. With $c=1$ and no fit to the strong-bias data ($\kappa_d$ is taken from weak bias), Eq.~\eqref{eq:strong} agrees with exact stationary solutions to within $5\%$ for $g\le0.1$ in all five geometries tested [Fig.~\ref{fig:strong}(a)]. At larger $g$ the ratio $c(g)$ of exact to approximate values depends very little on geometry: its spread across the five geometries falls from $1.4\times10^{-3}$ at $g=0.16$ to below $10^{-5}$ for $g\ge0.4$, and $c=1.074$, $1.118$, $1.190$, $1.322$ and $1.624$ at $g=0.16$, $0.25$, $0.40$, $0.63$ and $1$. This is what one expects of a correction confined to the core region when the screening length $1/m$ is short.

Two consequences follow. First, since $\pi_0(x_c)\simeq2g\,e^{-2g\ell}/L_y$ for $1/L\ll g\ll1$, the entropy production rises as $g^2$ in linear response and then falls as $g^3e^{-2g\ell}\ln(C/g)$. Its maximum lies at
\begin{equation}
g^*\ell=\frac32-\frac{1}{2\ln(C/g^*)}\simeq1.4 .
\label{eq:peak}
\end{equation}
Exact solutions, optimized in $g$, give $g^*\ell=1.36$ to $1.42$ for $\ell=15$ to $63$, within $0.02$ of Eq.~\eqref{eq:peak} (SM). Dislocations far upstream of the pile-up edge have exponentially small entropy production. Second, interactions are screened at the length $1/m\simeq1/g$. The weak-bias logarithmic interaction becomes $\propto K_0(gd)$, and pairs with $gd\gtrsim3$ dissipate as independent sources [Fig.~\ref{fig:strong}(b)]; the screened theory reproduces the exact pair ratio to within $0.03$ (SM). The screened kernel thus replaces the logarithmic interaction, while the reference density sets the weight of each core.

\begin{figure*}[t]
\centering
\includegraphics[width=0.92\textwidth]{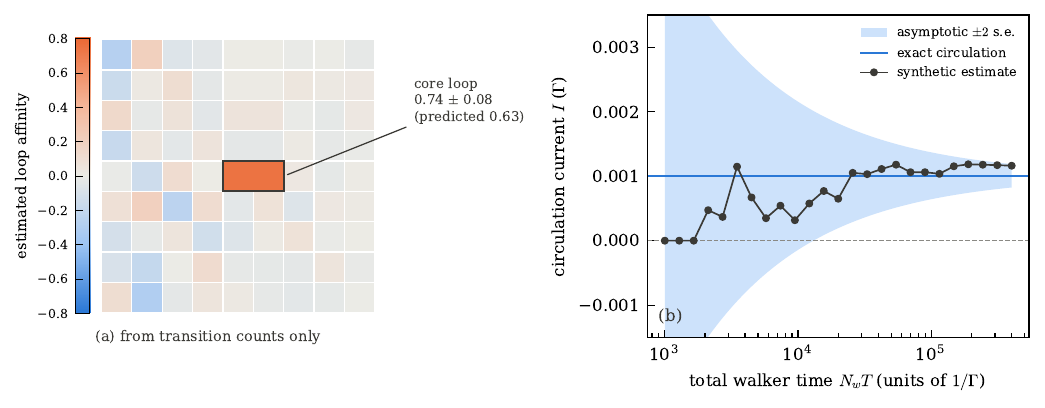}
\caption{\label{fig:expt}Synthetic experiment on a $10\times10$ lattice with one dislocation at the optimal bias. (a) Loop affinities estimated from the transition counts of one trajectory; only the core loop differs significantly from zero. (b) Running estimate of the circulation current (points), with the exact value and the asymptotic two-standard-error band computed from the exact current diffusion coefficient.}
\end{figure*}

\emph{Experimental design.} The predictions can be tested with tracked particles on designed lattices. The bias of Eq.~\eqref{eq:rates} cannot come from a static asymmetric substrate in a single equilibrium bath, whose rates obey detailed balance with respect to the substrate potential: the link-intrinsic rectification must be maintained by fuel, feedback or periodic driving. Four design rules follow from the theory.
\begin{itemize}
\item[(R1)] The bias must be intrinsic to each link (material frame), not a global force: a uniform tilt gives no affinity at a dislocation, which makes it the natural control for the positional currents.
\item[(R2)] The bias should be near the optimum, a link rectification ratio $W_{\rm fwd}/W_{\rm bwd}=e^{2g}$ with $g\ell\simeq1.4$ in large samples ($g^*=0.315$ for the $10\times10$ design below).
\item[(R3)] Loop affinities can be estimated from transition counts alone, $\Acon[\gamma]=\sum_{b\in\gamma}\ln(n^+_b/n^-_b)$, because dwell times cancel around a closed loop. With video tracking at frame interval $\Delta t$, the leading finite-frame errors also cancel around loops, so the affinity estimates are insensitive to the frame rate ($0.3\%$ error at $\lambda\Delta t=1$, with $\lambda\simeq4\Gamma$ the escape rate). The circulation current is not: counting single-bond moves undercounts it by $\simeq\lambda\Delta t$. This calls for $\lambda\Delta t\lesssim0.02$, or for a reweighting of the counts (SM) that leaves $0.1\%$ at $\lambda\Delta t=0.1$. Finite-resolution effects on entropy estimators in Markov networks are analyzed in Ref.~\cite{Fritz2025}. The same counts give $\bm\xi$, and hence $\mathbf V$, without a choice of cut.
\item[(R4)] Densities should be low, and Markovianity should be tested from waiting-time statistics and from the history dependence of transition probabilities; $\sigma$ of the resolved chain is then a lower bound on the physical dissipation.
\end{itemize}
The measurement time follows from fluctuations. Computing the mean and variance of the circulation current exactly, by perturbation theory of the tilted generator, we find that the time to estimate $I$ to relative precision $\varepsilon$ exceeds the thermodynamic-uncertainty bound $2\kB/(\varepsilon^2\sigma)$~\cite{Barato2015,Gingrich2016,Pietzonka2016b} by only $1.4$ to $4.8\%$ for $L=16$ to $8$, each at its optimal bias. Hence $T\simeq2\kB/(\varepsilon^2\sigma)$; for a $10\times10$ lattice at the optimal bias, $T_{0.2}\simeq8.1\times10^4/(\Gamma N_w)$ for $N_w$ independent walkers.

A synthetic trajectory illustrates the estimators [Fig.~\ref{fig:expt}]. A Gillespie trajectory on a $10\times10$ lattice ($g=0.315$, total walker time $4\times10^5/\Gamma$) gives a core-loop affinity of $0.74\pm0.08$, against the predicted $0.63$. All $75$ other loops are consistent with zero (largest $|z|=1.8$), and the circulation current is $(1.16\pm0.09)\times10^{-3}\Gamma$, against the exact $1.006\times10^{-3}\Gamma$. To calibrate the error bars we repeated the experiment $200$ times with independent walkers started from the stationary state ($40$ walkers for $10^4/\Gamma$ each). The nominal two-standard-error intervals contained the exact current in $96\%$ and the exact core affinity in $95.5\%$ of the replicates, and $4.7\%$ of non-core loops had $|z|>2$ (SM). Order-of-magnitude estimates for four platforms are given in Table~S1, and a concrete feedback-trap protocol in the SM:
\begin{itemize}
\item colloids in feedback traps with virtual lattice potentials~\cite{Jun2012};
\item holographic optical-trap lattices with link-specific, time-modulated ratchets~\cite{Curtis2002};
\item swimming bacteria in chamber lattices joined by funnels, whose orientation fixes the bias in the lattice frame~\cite{Galajda2007,Reichhardt2017};
\item DNA walkers on origami lattices, imaged in parallel~\cite{Lund2010,Chao2019}.
\end{itemize}
With the assumed aggregate rates $\Gamma N_w\approx1$ to $10\,\mathrm{s}^{-1}$, $\varepsilon=0.2$ takes roughly $2$ to $23$~h, before allowing for tracking errors or correlations.

\emph{Discussion.} For the hopping dynamics of Eq.~\eqref{eq:rates}, every dislocation with $\bg\cdot\bb\neq0$ is a point source of cycle affinity that drives circulation, crystal-frame drift and entropy production. The underlying statement is geometric: the curvature of the rate connection equals the bias paired with the torsion. Its consequences are quantitative:
\begin{itemize}
\item at weak bias, an exact electrostatic quadratic form, with logarithmic growth in system size at fixed density, or in separation for a dipole (coefficients proved), and a numerically determined core constant;
\item a crystal-frame drift $\mathbf V=\sum_k\bb_kI_k$, exactly parallel to $\bb$ for one dislocation, with an Onsager-symmetric mobility at weak bias;
\item starvation and screening at strong bias, with a peak at $g\ell\simeq1.4$ given by Eq.~\eqref{eq:peak};
\item in the lattices tested at optimal bias, a measurement time for the circulation current that lies within $5\%$ of the thermodynamic uncertainty bound, with calibrated estimators.
\end{itemize}
The thermodynamic criterion $\bg\cdot\bb\neq0$ differs from the spectral criterion of the dislocation skin effect in the weak-index models of Refs.~\cite{Schindler2021,Bhargava2021}, which requires a Burgers vector transverse to the nonreciprocal hopping. For the rates of Eq.~\eqref{eq:rates} with reflecting boundaries, a transverse dislocation contributes zero affinity to a loop around its core. If $\bg\cdot\bb_k=0$ for every core, then $\bg\cdot\be_b=\bg\cdot(\dd\bm x)_b$ on every bond, $\pi\propto e^{2\bg\cdot\bm x}$, and $\Pi^{-1/2}W\Pi^{1/2}$, with $W$ the generator and $\Pi=\mathrm{diag}(\pi)$, is symmetric and has a real spectrum. This is consistent with the open-boundary tests in Refs.~\cite{Schindler2021,Panigrahi2022}: the skin modes of Refs.~\cite{Schindler2021,Bhargava2021} arise on the torus, where the affinity of the nonreciprocal hopping sits on non-contractible cycles. When $\bg\cdot\bb\neq0$ the generator usually acquires complex eigenvalues, which by themselves certify $\sigma>0$~\cite{Hunt2026holonomy}, but not always. On an $11\times11$ lattice with $|\bg|=0.01$ at $45^\circ$ to $\bb$, the spectrum is real to machine precision while $\sigma>0$ (SM, Sec.~S5). The spectral studies describe where eigenmodes localize; the results here quantify entropy production for the specified rates, core construction and boundary conditions, and how precisely it can be measured. Open problems include the convergence of the $O(1)$ remainder in $G(c,c)$, which would make $\kappa_d$ an exact constant, dislocation lines in three dimensions (where Eq.~\eqref{eq:coulomb} predicts entropy production per unit length $\propto\ln L$), disclinations (around which a bias locked to the lattice cannot be single-valued and must jump across a seam), and interacting walkers.

\begin{acknowledgments}
\emph{Use of AI tools.} The author conceived and directed the study and revised the manuscript, including the presentation of the analytical results and the distinction between the proved logarithmic coefficients and the numerically estimated core constant. He worked through the torsion-affinity and drift identities, the calculation of the core constant, and the strong-bias mapping. On a separate computer, he reran the calculations of an earlier draft, including the largest lattices, and later made a quick run that included the crystal-frame drift checks. The outputs of those runs agreed with the archived results under the comparison rule stated in the archive's README.

Claude (Anthropic; Claude Opus~5.5) assisted with derivations, numerical code and calculations, literature searches, and drafting the text and figures. ChatGPT (OpenAI; GPT-6.2 Astra) reviewed the manuscript against the literature and repeated key calculations in a separate computing environment. Those checks identified a checkpoint error in an earlier synthetic-current estimate, which has been corrected. ChatGPT proposed and drafted the variational arguments for the single-dislocation and neutral-pair logarithmic coefficients, and the author personally worked through both proofs step by step. Claude checked the arguments against the lattice constructions, incorporated them into the supplement, and reproduced and extended the numerical checks. The author's own reruns did not include the two scripts added later to check the logarithmic bounds (\texttt{log\_bounds.py} and \texttt{log\_bounds\_large.py}). The author takes responsibility for the final manuscript and its conclusions. All code and data are available as ancillary files with the arXiv version of this article.
\end{acknowledgments}


\clearpage
\onecolumngrid
\begin{center}
\textbf{\large Supplemental Material}
\end{center}
\setcounter{equation}{0}
\setcounter{figure}{0}
\setcounter{table}{0}
\renewcommand{\theequation}{S\arabic{equation}}
\renewcommand{\theHequation}{supp.\arabic{equation}}
\renewcommand{\thetable}{S\arabic{table}}
\renewcommand{\thesection}{S\arabic{section}}

\section{Linear response: the quadratic form}

Let $\dd$ be the bond-site incidence matrix, $(\dd\psi)_b=\psi_t-\psi_s$ for $b=(s\to t)$. Write $N_w\pi=\rho(1+\psi)$ with $\psi=O(g)$. Expanding Eq.~\eqref{eq:rates}, $J_b=\Gamma\rho[e^{\bg\cdot\be_b}(1+\psi_s)-e^{-\bg\cdot\be_b}(1+\psi_t)]=\Gamma\rho(\Acon_b-(\dd\psi)_b)+O(g^2)$. Stationarity, $\dd^{\mathsf T}J=0$, fixes $\psi$ by $\dd^{\mathsf T}\dd\psi=\dd^{\mathsf T}\Acon$ (Neumann problem). The entropy production obeys the exact identity $\sigma=\kB\sum_bJ_b\Acon_b$ (the current paired with the connection~\cite{Schnakenberg1976,Polettini2012}), and $\sum_bJ_b(\dd\psi)_b=\sum_v\psi_v(\dd^{\mathsf T}J)_v=0$. Hence $\sigma=\Gamma\rho\kB\|H\|^2+O(g^3)$ with $H=\Acon-\dd\psi$, the orthogonal projection of $\Acon$ onto the cycle space. For a planar graph the cycle space is spanned by the boundaries $\partial f$ of bounded faces, so $H=\sum_fs_f\partial f$. Pairing with $\partial f'$ gives $\sum_fM_{f'f}s_f=(\dd\Acon)_{f'}$, where $M_{ff}$ is the number of edges of $f$ and $M_{ff'}=-1$ for faces sharing an edge: $M$ is the dual Laplacian with the outer face grounded. Thus $\|H\|^2=F^{\mathsf T}M^{-1}F$ with $F_f=(\dd\Acon)_f=2\bg\cdot\bb_f$, which is Eq.~\eqref{eq:coulomb}. In circuit language this is mesh analysis~\cite{DoyleSnell1984}, with the stream function $s=\sum_kq_kG(\cdot,c_k)$ as mesh currents; it is the planar, face-basis form of Schnakenberg's cycle linear response~\cite{Schnakenberg1976}, and the lattice analogue of the vorticity potential of Ref.~\cite{Yang2021}. Computing the quadratic form in the primal (least-squares) and dual (mesh) formulations gives the same values to machine precision on the lattices tested.

\emph{Exact identity, Eq.~\eqref{eq:sigmaI}.} With $\varphi=2\bg\cdot\bm x$ (laboratory coordinates), $\Acon'=\Acon-\dd\varphi$ vanishes on every bond whose laboratory displacement equals its crystal label. The bonds bridging the removed half-column have laboratory length $2$ and label $+\hat x$, so there $\Acon'=-2g$. Since $\sum_bJ_b(\dd\varphi)_b=0$ in the stationary state, $\sigma=\kB\sum_bJ_b\Acon'_b=\kB\,q\,I$, where $I$ is the net current through the cut. This holds at all $g$. On a $40\times40$ lattice the two sides agree to better than $10^{-10}$ (relative) for $g\le1$; for much smaller $\sigma$ see Sec.~S3.

\emph{Asymptotics.} For the unit-conductance Laplacian on $\mathbb{Z}^2$, the Dirichlet Green's function in a domain of linear size $L$ satisfies $G_D(z,z)=(2\pi)^{-1}\ln R_D(z)+\kappa_0+o(1)$, with $\kappa_0=(\gamma+\tfrac32\ln2)/2\pi$~\cite{LawlerLimic2010,KozmaSchreiber2004}. The effective resistance between points separated by $d$ along an axis is $R_{\rm eff}=\pi^{-1}\ln d+2\kappa_0+O(d^{-2})$~\cite{Cserti2000}. For a perfect-lattice control, a plaquette vortex at the center of an $L\times L$ square, these formulas match the computed entropy production to within $10^{-5}$ for $L=256$ to $2048$ with no free parameters. On the dislocated lattice the coefficient $1/2\pi$ is proved below; the constant and the convergence of the remainder are not, and rest on the following numerics. The core constant is $\kappa_d=\kappa_0+\Delta_1/4$, where $\Delta_1$ is the difference between the dislocation and the control at the same position. That difference is $-0.27826$, $-0.27792$, $-0.27775$, $-0.27767$ for $L=256$ to $2048$; its successive changes halve with $L$, consistent with a $1/L$ correction, and extrapolation gives $\Delta_1=-0.27760(2)$. The quoted uncertainty covers this extrapolation. $\kappa_d$ refers to the pentagonal core of Fig.~\ref{fig:field}; another core construction would have a different constant.

\emph{Leading logarithm on the dislocated lattice.} Embed the graph with its laboratory coordinates and straight bonds. Its bounded faces are unit squares, the core pentagon $c$ (the rectangle $[x_0-1,x_0+1]\times[y_0,y_0+1]$ with the extra vertex $(x_0,y_0)$) and the $2\times1$ rectangles above it, each bounded by two bridging bonds of length $2$. Every primal bond gives one dual edge of unit conductance; a bond on the sample boundary gives an edge from its face to the grounded exterior, so a corner face has two parallel edges to ground. With this convention $M_{ff}$ is the number of edges of $f$, as above, and $G(c,c)$ is the effective resistance $R_{\rm eff}$ between $c$ and the exterior~\cite{DoyleSnell1984}.

\emph{Proposition.} If the core lies at distance at least $\alpha L$ from the sample boundary, with fixed $\alpha>0$, then $G(c,c)=(2\pi)^{-1}\ln L+O(1)$, with the $O(1)$ depending only on $\alpha$.

\emph{Proof.} Put the origin at $(x_0,y_0+\tfrac12)$, inside $c$; no bond comes closer to it than $\tfrac12$. One estimate is used twice. Let $f$ be smooth with $|\nabla^kf|=O(r^{-k})$ for $k=1,2,3$, and let $e$ be a unit horizontal or vertical edge with midpoint $\bm m$ at distance $r\ge2$ from the origin. Then $[f(\bm m+e/2)-f(\bm m-e/2)]^2$ differs from the integral of $(e\cdot\nabla f)^2$ over the unit square centered on $\bm m$ by $O(r^{-3})$. These squares tile the plane once for the horizontal edges and once for the vertical ones, and an annulus of unit width at radius $r$ contains $O(r)$ edges, so a sum of squared increments over unit edges equals $\int|\nabla f|^2\,\dd^2x$ over the region their squares cover, up to $\sum_rO(r^{-2})=O(1)$. The half-column above the core meets each such annulus in $O(1)$ bonds and dual edges (one bridging bond, one rectangle and its four dual edges), of length at most $2$ and squared increment $O(r^{-2})$ each. These edges, the strip of width $2$ that the unit squares leave uncovered along the half-column, and the $O(1)$ edges within distance $2$ of the origin change the sums by $O(1)$.

(i) Lower bound. Take $r_0=1$ and $R=\alpha L/2$, and give each face $f$ the voltage $v(f)=\ell(|\bm x_f|)$ at its center $\bm x_f$ (the origin for $c$), with $\ell(r)=\ln(R/r_0)$ for $r\le r_0$, $\ln(R/r)$ for $r_0<r<R$ and $0$ for $r\ge R$; the exterior has $v=0$. Faces next to the exterior lie beyond $R$, so the edges to ground carry no energy. Dual edges join face centers at distance $1$, except the horizontal edges of the rectangles, of length $\tfrac32$. Away from the cutoffs the estimate applies with $|\nabla\ell|=1/r$; the $O(1)$ edges near $r=r_0$ and the $O(R)$ edges that straddle $r=R$, each with $(\Delta v)^2=O(R^{-2})$, add $O(1)$. Hence $E(v)=2\pi\ln(R/r_0)+O(1)$. Dirichlet's principle, $R_{\rm eff}\ge v(c)^2/E(v)$, with $v(c)=\ln(R/r_0)=\ln L+O(1)$, gives $G(c,c)\ge(2\pi)^{-1}\ln L-O(1)$.

(ii) Upper bound. Orient each bond $b$ and let $\Delta\theta_b\in(-\pi,\pi)$ be the increment of the polar angle along it. Send the current $\Delta\theta_b/2\pi$ across the dual edge of $b$, from the face on the left of $b$ to the face (or exterior) on its right. The net current out of a bounded face is the increment of $\theta$ around its counterclockwise boundary divided by $2\pi$, that is, its winding number about the origin: $1$ for $c$ and $0$ for every other bounded face. The exterior therefore absorbs unit current, and this is an exact unit flow from $c$ to ground, including on the bridging bonds and the edges to ground. Since $\Delta\theta_b=\int_b\nabla\theta\cdot\dd\bm x$ with $|\nabla\theta|=1/r$, and the sample lies within distance $\sqrt2L$ of the origin, the estimate gives $\sum_b\Delta\theta_b^2\le2\pi\ln L+O(1)$. Thomson's principle, $R_{\rm eff}\le\sum_b(\Delta\theta_b/2\pi)^2$, gives $G(c,c)\le(2\pi)^{-1}\ln L+O(1)$, for any position of the core. $\square$

The proof bounds the remainder but does not show that it converges, so $\kappa_d$ and the conformal-radius form of Eq.~\eqref{eq:single} rest on the numerics above. Multiplied by $\Gamma\rho\kB q^2$, the Proposition gives the logarithmic coefficient of Eq.~\eqref{eq:single}, with the limit $g\to0$ taken first at fixed $L$; for $\bg\parallel\bb$ and $|\bb|=1$, $|V|\sigma/(\Gamma\kB g^2)=4G(c,c)$ has slope $2/\pi$ in $\ln L$.

\emph{Neutral dipole.} In the geometry of Eq.~\eqref{eq:dipole} a segment of $d$ sites is removed from one column, leaving a pentagonal core $c_\pm$ at each end, with centers $d$ apart and the slit of bridging bonds between them. For $q_\pm=\pm q$, Eq.~\eqref{eq:coulomb} gives $\sigma=\Gamma\rho\kB q^2R_{\rm pair}$ with $R_{\rm pair}=G(c_+,c_+)+G(c_-,c_-)-2G(c_+,c_-)$. The source $e_{c_+}-e_{c_-}$ is neutral, so $R_{\rm pair}$ is the effective resistance between $c_+$ and $c_-$ in the dual network, with the exterior an ordinary vertex.

\emph{Proposition.} If each core lies at distance at least $d/3+2$ from the sample boundary, then $R_{\rm pair}=\pi^{-1}\ln d+O(1)$, with the $O(1)$ bounded uniformly in $d\ge4$ and $L$.

\emph{Proof.} Put origins $\bm o_\pm$ inside $c_\pm$, as before, and let $r_\pm$ be the distances from them. (i) Lower bound. With $\ell$ as above but cut off at $\rho=d/3$ instead of $R$, set $v(f)=\ell(r_+)-\ell(r_-)$ at face centers, and $v=0$ on the exterior. The two disks of radius $\rho$ are disjoint and lie inside the sample, so the edges to ground carry no energy. Within each disk the slit is a straight segment ending at the core, as for a single dislocation, so each disk contributes $2\pi\ln(\rho/r_0)+O(1)$, and the edges that straddle the disk boundaries add $O(1)$. Hence $E(v)=4\pi\ln d+O(1)$ and $v(c_+)-v(c_-)=2\ln(\rho/r_0)=2\ln d+O(1)$, and Dirichlet's principle gives $R_{\rm pair}\ge(2\ln d+O(1))^2/(4\pi\ln d+O(1))=\pi^{-1}\ln d-O(1)$. (ii) Upper bound. Send $(\Delta\theta^+_b-\Delta\theta^-_b)/2\pi$ across bond $b$, the difference of the angle flows about $\bm o_+$ and $\bm o_-$. By the winding argument the net outflow is $+1$ at $c_+$, $-1$ at $c_-$ and $0$ at every other face, the exterior included: an exact unit flow from $c_+$ to $c_-$. Its field is $\nabla\theta^+-\nabla\theta^-$, with $|\nabla\theta^\pm|=1/r_\pm$. Where $r_+<d/2$, $|\nabla\theta^-|\le2/d$, so the energy there is $2\pi\ln d+O(1)$, the cross term and $|\nabla\theta^-|^2$ adding $O(1)$; likewise where $r_-<d/2$. Outside both of these disks and within $2d$ of the midpoint the field is $O(1/d)$ on an area $O(d^2)$, which gives $O(1)$. Farther out the two fields cancel to $O(d/r^2)$, and $\int_{2d}^\infty(d/r^2)^2\,r\,\dd r=O(1)$. The bonds along the slit have increments $O(1/r_++1/r_-)$, whose squares sum to $O(1)$, and the lattice-sum estimate applies as before. The flow energy is therefore $(4\pi\ln d+O(1))/4\pi^2$, and Thomson's principle gives $R_{\rm pair}\le\pi^{-1}\ln d+O(1)$. $\square$

The proof fixes the coefficient of $\ln d$ only. The constant in Eq.~\eqref{eq:dipole}, its equality with $2\kappa_d$ and the $(a'+b'\ln d)/d$ correction remain numerical (Sec.~S3).

\emph{Numerical check of the bounds.} The script \texttt{log\_bounds.py} lists the faces of the embedded graph explicitly, checks Euler's formula, computes $G(c,c)$ by a sparse direct solve, and evaluates both single-core bounds ($r_0=1$, $R$ the distance from the origin to the nearest sample edge) for $L=32$ to $1024$, with the core centered at $(L/2,L/2-1)$ or off-center at $(\lfloor L/4\rfloor,\lfloor L/3\rfloor)$. In all twelve cases $G(c,c)$ lies between the bounds, both of which stay within $0.23$ of it, and the angle flow has divergence $1$, $0$ and $-1$ to within $2\times10^{-15}$. For the centered core and $L\le256$, $G(c,c)$ agrees with the primal solver of Sec.~S3 to better than $10^{-10}$. Between $L=512$ and $1024$ the increments of $G(c,c)$, of the lower bound and of the upper bound, divided by $\ln2$, are $0.15921$, $0.15937$ and $0.15934$ for the centered core and $0.15922$, $0.15886$ and $0.15922$ off-center, consistent with $1/2\pi=0.15915$; these are checks of the construction, not estimates of the coefficient, which the proof fixes.

For the dipole the same script uses the slit geometry of Eq.~\eqref{eq:dipole}, with $\rho=d/3$, for $d=16$ at $L=128$, $256$, $512$ and $1024$, and for $d=8$, $16$, $32$, $64$ and $128$ at $L=512$. In all eight cases $R_{\rm pair}$ lies between the bounds, both of which stay within $0.68$ of it; the difference flow has divergence $+1$ and $-1$ at the cores and $0$ elsewhere, the exterior included, to within $4\times10^{-16}$; and $R_{\rm pair}$ agrees with the primal solver for $L\le256$ to better than $10^{-10}$, and with the dipole energies of Fig.~\ref{fig:scaling}(b) at $L=512$ and $1024$ to better than $10^{-8}$. At fixed $d=16$, $R_{\rm pair}=1.26998$, $1.27748$, $1.27935$ and $1.27982$ for $L=128$ to $1024$. It changes by $7.5\times10^{-3}$, $1.9\times10^{-3}$ and $4.7\times10^{-4}$ per doubling of $L$, a factor of four less each time, consistent with an $O(L^{-2})$ finite-size correction. Raw slopes in $\ln d$ at fixed $L$ approach $1/\pi$ only slowly (Sec.~S3) and are not used as estimates.

\section{Strong bias: mapping to the screened Laplacian}

Expand about the exact skin state of the perfect lattice, $\pi=\pi_0(1+\psi)$ with $\pi_0=e^{2\bg\cdot\bm x}/Z_0$. On ordinary bonds $J_b=F_b(\psi_s-\psi_t)$ exactly, with $F_b=\Gamma e^{2gx_b}/Z_0$ the reference bond flux and $x_b$ the bond midpoint. On cut bonds, to leading order in the local affinity, $J_b=F_b(\Acon'_b+\psi_s-\psi_t)$. The problem is again a projection, now with weights $F_b$. Mesh analysis gives $\sigma=\kB F^{\mathsf T}M_F^{-1}F$, with $M_F$ the dual Laplacian whose edge conductances are the primal resistances $1/F_b\propto e^{-2gx_e}$. For the square lattice, one checks directly that
\begin{equation}
M_F=\frac{Z_0}{\Gamma}\,D\,(-\Delta+m^2)\,D,\qquad D=\mathrm{diag}(e^{-gx_f}),\qquad m^2=2(\cosh g-1),
\end{equation}
including the Dirichlet rows at the boundary, because each face has two horizontal dual edges at $x_f\pm\tfrac12$ and two vertical ones at $x_f$. Therefore $[M_F^{-1}]_{cc}=(\Gamma/Z_0)e^{2gx_c}G_m(c,c)$, which is Eq.~\eqref{eq:strong} with $c=1$. Near the half-column bridged by the cut this identity holds only to $O(g)$, and the leading-order treatment of the cut bonds is also approximate; these local corrections are the origin of $c(g)$. The bulk asymptotics $G_m(0)=(4\pi)^{-1}\ln(32/m^2)+o(1)$ were checked to $2\times10^{-4}$ at $m=0.02$ and $0.05$, and are equivalent to $(2\pi)^{-1}[\ln(2/m)-\gamma]+\kappa_0$; replacing $\kappa_0$ by $\kappa_d$ and $m$ by $g$ gives $(2\pi)^{-1}\ln(C/g)$ with $C=2e^{2\pi\kappa_d-\gamma}$. For a single walker on an $L_x\times L_y$ sample, $\pi_0(x_c)=e^{2gx_c}(e^{2g}-1)/[L_y(e^{2gL_x}-1)]\simeq(1-e^{-2g})e^{-2g\ell}/L_y$, with $\ell=L_x-1-x_c$.

\emph{Peak position.} For $1/L\ll g\ll1$, $\sigma\propto g^2\cdot g\,e^{-2g\ell}\cdot\ln(C/g)$, and $\dd\ln\sigma/\dd g=3/g-2\ell-1/[g\ln(C/g)]=0$ gives Eq.~\eqref{eq:peak}.

\section{Numerical methods and data}

Exact stationary states were obtained in the skin gauge $\pi_v=e^{2gx_v}u_v$ by sparse LU decomposition, with $\sigma$ evaluated from Eq.~\eqref{eq:sigmaI}. The direct formula $\sigma=\kB\sum_bJ_b\ln(W_{ts}\pi_s/W_{st}\pi_t)$ loses precision once $\sigma$ falls below about $10^{-28}\kB\Gamma$ per walker, because of cancellation on nearly balanced bonds far from the core; it was used as a check only above that level. Very small values were validated with a second formulation. Writing $\pi=\pi_0u$ with $\pi_0$ the unnormalized skin state, every ordinary bond carries $J_b=F_b(u_s-u_t)$ exactly, and after symmetric diagonal scaling by $e^{\mp g(x-x_c)}$ the linear system for $u$ has entries of order one. The two solvers agree to $2\times10^{-12}$ (relative) at all $25$ points tested (the five geometries of Fig.~\ref{fig:strong}, $0.1\le g\le1$), down to $\sigma\simeq1.5\times10^{-57}$. A $60$-digit dense solve of the original generator ($L=16$, $x_c=4$, $g=3$) agrees with both to twelve significant figures at $\sigma=7.41\times10^{-30}$, where the direct formula returns only rounding noise of order $10^{-28}$, whose value depends on the machine. Linear-response values, Eq.~\eqref{eq:coulomb}, were obtained independently for lattices up to $2048\times2048$ ($4.2\times10^6$ states) by solving the normal equations with algebraic-multigrid-preconditioned conjugate gradients (relative residual $10^{-12}$). At $g=10^{-4}$ the two methods agree to $10^{-4}$, consistent with the $O(g^3)$ remainder. The code was written with AI assistance (see Acknowledgments) and checked as described in this section.

\emph{Dipole fit.} Let $\Delta(d)$ be the difference between the dislocation dipole and the perfect-lattice vortex dipole at the same positions, in units of $\Gamma\rho\kB g^2$. Over $d=4$ to $256$ (with $L=1024$ for $d\le32$ and $L=2048$ beyond), $\Delta(d)=\Delta_\infty+(a+b\ln d)/d$ gives $\Delta_\infty=-0.5548(4)$, $a=0.337(9)$ and $b=0.374(6)$, with a maximal residual of $6\times10^{-4}$. This agrees with $2\Delta_1=-0.5552$. A pure power law has three times the maximal residual ($1.8\times10^{-3}$) and gives $\Delta_\infty=-0.565(2)$, inconsistent with $2\Delta_1$. In Eq.~\eqref{eq:dipole}, $a'=a/4$ and $b'=b/4$. The functional form is empirical; we have not derived it.

\emph{Strong bias.} Equation~\eqref{eq:strong} with $c=1$ was compared with exact solutions for $(L,x_c)=(32,16)$, $(64,32)$, $(128,64)$, $(64,16)$ and $(64,48)$ over $10^{-3}\le g\le1$. The ratio exact/theory lies in $[0.996,1.048]$ for $g\le0.1$. At larger $g$ its spread across the five geometries is $1.4\times10^{-3}$ at $g=0.158$, $4.9\times10^{-4}$ at $g=0.200$, $2.2\times10^{-5}$ at $g=0.316$ and below $3\times10^{-6}$ for $g\ge0.4$; we quote $c(g)$ as the average over geometries. Peak positions were obtained by bounded optimization of the exact $\sigma(g)$, refined to $10^{-5}$ in $g$: $g^*\ell=1.374$, $1.402$, $1.419$, $1.416$ and $1.360$ for the five geometries in the order listed, against $1.365$, $1.386$, $1.402$, $1.396$ and $1.365$ from Eq.~\eqref{eq:peak} and $1.350$, $1.390$, $1.413$, $1.407$ and $1.336$ from Eq.~\eqref{eq:strong} with $c=1$. For pairs, the screened theory represents each core by one plaquette of the perfect lattice, with the self-terms shifted by the weak-bias core shift $\Delta_1$ and no further fit. It reproduces the exact ratio $\sigma_{\rm pair}/(\sigma_1+\sigma_2)$ to within $0.002$, $0.008$, $0.018$ and $0.032$ at $d=32$, $16$, $8$ and $4$ (over $0.005\le g\le0.4$); the residual is the short-distance correction of Eq.~\eqref{eq:dipole}, which the screened theory omits.

\emph{Code and data.} The Python scripts and data files for every number and figure in this Letter, with a reproduction guide that maps each result to its script, are available as ancillary files with the arXiv version of this article.

\section{Experimental design}

Table~\ref{tab:platforms} collects order-of-magnitude estimates for a $10\times10$ lattice with the core at the center, at the optimal bias ($g^*=0.315$, so a link rectification ratio $W_{\rm fwd}/W_{\rm bwd}=e^{2g^*}\simeq1.9$), and for relative precision $\varepsilon=0.2$ on the circulation current, $T\simeq8.1\times10^4/(\Gamma N_w)$. The rates $\Gamma$ and walker numbers $N_w$ are assumptions to be refined for each setup. For other lattice sizes at their optimal bias (core at the center, single walker), $\sigma^*/(\kB\Gamma)=1.57\times10^{-3}$, $6.34\times10^{-4}$, $3.06\times10^{-4}$ and $9.84\times10^{-5}$, and $\Gamma T_{0.2}=3.3\times10^4$, $8.1\times10^4$, $1.7\times10^5$ and $5.2\times10^5$, for $L=8$, $10$, $12$ and $16$.

\begin{table}[h]
\caption{\label{tab:platforms}Candidate platforms. All estimates are order of magnitude.}
\begin{ruledtabular}
\footnotesize
\begin{tabular}{p{3.0cm}p{3.7cm}p{2.6cm}p{2.4cm}p{1.3cm}p{3.6cm}}
\raggedright Platform & \raggedright Link-intrinsic bias & \raggedright Dislocation & \raggedright $\Gamma$, $N_w$ & \raggedright $T_{0.2}$ & \raggedright Main caveat\tabularnewline
\colrule
\raggedright Feedback trap, one colloid~\cite{Jun2012} & \raggedright Controller sets rates by link label & \raggedright Programmed in the virtual lattice & \raggedright $3\,\mathrm{s^{-1}}$, $1$ & \raggedright $\sim8\,$h ($\sim3\,$h for $L=8$) & \raggedright Single particle; long runs\tabularnewline
\raggedright Holographic trap lattice~\cite{Curtis2002} & \raggedright Asymmetric, time-modulated link potentials & \raggedright Designed trap pattern & \raggedright $0.5\,\mathrm{s^{-1}}$, $20$ & \raggedright $\sim2\,$h & \raggedright Link-specific ratchets; exclusion at higher filling\tabularnewline
\raggedright Swimmers in chamber lattices~\cite{Galajda2007,Reichhardt2017} & \raggedright Funnel orientation fixed in the lattice frame & \raggedright Extra half-row of chambers & \raggedright $0.1\,\mathrm{s^{-1}}$, $100$ & \raggedright $\sim2\,$h & \raggedright Non-Markovian runs; interactions\tabularnewline
\raggedright DNA walkers on origami~\cite{Lund2010,Chao2019} & \raggedright Polar footholds with renewable fuel & \raggedright Extra half-row of footholds & \raggedright $0.01\,\mathrm{s^{-1}}$, $10^3$ tiles & \raggedright $\sim2\,$h & \raggedright Requires reversible, fuel-driven walker design\tabularnewline
\end{tabular}
\end{ruledtabular}
\end{table}

\emph{A concrete protocol.} In a feedback trap~\cite{Jun2012} a single colloid moves in a virtual potential imposed by a controller that measures its position at intervals much shorter than $1/\Gamma$. A lattice of wells separated by barriers $\Delta U\gg\kB T$ gives hopping rates $\Gamma\propto e^{-\Delta U/\kB T}$ between neighboring wells. To realize Eq.~\eqref{eq:rates}, the controller identifies the occupied well $v$ and, while the particle remains there, shifts the barrier to each neighbor $w$ by $-\kB T\,\bg\cdot\be_{v\to w}$, where $\be_{v\to w}$ is the crystal label of that link. The rates are then $\Gamma e^{\pm g}$ along the bias and $\Gamma$ across it, to the extent that Kramers' law holds and the occupied well is assigned unambiguously at each crossing. Because the potential depends on the occupied well, it is not a static potential and the controller does work; that work is the physical cost of the bias and is not part of $\sigma$. The dislocation is programmed by the connectivity of the wells, and the control (R1) replaces the label-dependent shift by a uniform tilt. Feedback latency and the update interval must be short compared with the barrier-crossing time.

\emph{Control experiment.} The control (R1) replaces the link-intrinsic bias by a uniform force $\bm F$. Then $\Acon_b=\bm F\cdot\Delta\bm r_b/\kB T$ with $\Delta\bm r_b$ the laboratory displacement, which sums to zero around every loop, so the circulation and $\sigma$ must vanish within error. This tests the positional currents; it does not test the cost of maintaining the bias.

\emph{Synthetic experiment.} The trajectory of Fig.~\ref{fig:expt} is a single Gillespie run (seed $20261029$) of total time $4\times10^5/\Gamma$, started at a fixed site, analyzed with the estimators of (R3). The error on each loop affinity is $\big[\sum_b(1/n_b^++1/n_b^-)\big]^{1/2}$, and the current band uses the exact diffusion coefficient $D$ of the circulation current, $\mathrm{Var}(Q_T)\simeq2DT$. An earlier version of this analysis divided the count at the last checkpoint before the end of the run by the full run time; the values given here use the count at the end of the run (465 net crossings).

\emph{Coverage study.} We generated $200$ replicate experiments, each with $40$ independent walkers drawn from the stationary distribution and observed for $10^4/\Gamma$ (total walker time $4\times10^5/\Gamma$, as in Fig.~\ref{fig:expt}; seed $7$). For the current we used $\hat I\pm2(2D/N_wT)^{1/2}$ and for the core affinity $\hat\Acon\pm2\big[\sum_b(1/n_b^++1/n_b^-)\big]^{1/2}$. The intervals contained the exact values in $96.0\%$ (current) and $95.5\%$ (core affinity) of replicates, against the nominal $95.4\%$; the binomial standard error is $1.5\%$. Across replicates the current estimates have mean $1.011\times10^{-3}\Gamma$ and standard deviation $9.28\times10^{-5}\Gamma$, against the asymptotic $9.08\times10^{-5}\Gamma$; the core-affinity estimates have mean $0.631$ and standard deviation $0.078$, against a mean reported error of $0.077$. Of the non-core loop $z$-scores, $4.7\%$ exceed $2$ in magnitude (expected $4.6\%$). The smallest bond count in any replicate was $44$, so no zero counts arose.

\emph{Finite frame rate.} With tracking at frame interval $\Delta t$, the counts $n_b^\pm$ of single-bond moves between consecutive frames converge to $\pi_sP_{ts}$ and $\pi_tP_{st}$, with $P=e^{W\Delta t}$; frames whose displacement cannot be assigned to a single bond are discarded. Every path from $s$ to $t$ carries the rate factor $e^{\bg\cdot\Delta\bm\xi}$, where $\Delta\bm\xi$ is its displacement in crystal coordinates, and its reverse carries $e^{-\bg\cdot\Delta\bm\xi}$ with the same dwell-time weight. Since $\Delta\bm\xi=\be_b$ unless the path winds around a core, $\ln(P_{ts}/P_{st})=2\bg\cdot\be_b$ up to contributions from paths that encircle a core within a single frame. For the pentagonal core these need at least four jumps, so their weight relative to the direct jump is of order $(\lambda\Delta t)^3$. For the lattice of Fig.~\ref{fig:expt}, where the largest escape rate is $\lambda=4.1\,\Gamma$, the core affinity changes by $3\times10^{-6}$ (relative) at $\lambda\Delta t=0.1$, $0.04\%$ at $\lambda\Delta t=0.5$ and $0.3\%$ at $\lambda\Delta t=1$, and every other face stays below $4\times10^{-4}$. The current behaves differently. For adjacent sites on this triangle-free graph, $(W^2)_{ts}=-(\lambda_s+\lambda_t)W_{ts}$, where $\lambda_v$ is the escape rate from site $v$, so $P_{ts}=W_{ts}\Delta t\,[1-(\lambda_s+\lambda_t)\Delta t/2]+O(\Delta t^3)$: to leading order, a move is lost when a second jump occurs in the same frame (paths of three jumps can also end on a neighboring site, at higher order). The circulation estimated from single-bond moves, and with it $\sigma=\kB qI$, is therefore low by $1.0\%$, $9.3\%$ and $25\%$ at $\lambda\Delta t=0.01$, $0.1$ and $0.3$. Weighting each counted move on bond $(s,t)$ by $e^{(\lambda_s+\lambda_t)\Delta t/2}$ removes the first-order error: the residual bias is $0.08\%$ at $\lambda\Delta t=0.1$ and $0.7\%$ at $0.3$. Here $\lambda_v$ are the design rates; estimating them from frame-resolved dwell times would need its own correction for missed jumps. All values in this paragraph are exact for the stated model and parameters, computed from $e^{W\Delta t}$. Temporal coarse-graining of waiting-time estimators is analyzed in Ref.~\cite{Fritz2025}.

\section{Crystal-frame drift and spectra}

\emph{Vector identity, Eq.~\eqref{eq:drift}.} Orient each bond $b=(s\to t)$ and let $\chi_k(b)=+1$ if $b$ crosses the cut of core $k$ clockwise, $-1$ if counterclockwise, and $0$ otherwise. Bonds that bridge a removed half-column or half-row have laboratory length $2$ and an ordinary label, so every label satisfies
\begin{equation}
\be_b=(\dd\bm x)_b-\sum_k\bb_k\,\chi_k(b).
\label{eq:Slabel}
\end{equation}
Stationarity gives $\sum_bJ_b(\dd\bm x)_b=\sum_v\bm x_v(\dd^{\mathsf T}J)_v=0$, as in Sec.~S1. Hence $\mathbf V=\sum_bJ_b\,\be_b=\sum_k\bb_kI_k$, with $I_k=-\sum_b\chi_k(b)J_b$ the counterclockwise current through cut $k$. Only stationarity enters, so the identity holds for any rates. Equivalently, write the divergence-free current as $J=\sum_fs_f\,\partial f$ with $s=0$ on the outer face (Sec.~S1). Then $\mathbf V=\sum_fs_f\,\bb_f$: the stream function paired with the discrete torsion, to which only the cores contribute, with $s_{c_k}=I_k$. This is the lattice form of $V^a=\int\psi\,T^a$.

\emph{Trajectories.} A jump across bond $b$ changes $\bm\xi$ by $\be_b$, so by Eq.~\eqref{eq:Slabel}, along any trajectory,
\begin{equation}
\bm\xi(t)=\bm x(t)-\bm x(0)+\sum_k\bb_kN_k(t),\qquad N_k\in\mathbb{Z},
\label{eq:Straj}
\end{equation}
where $N_k$ is the net number of counterclockwise crossings of cut $k$. A jump $s\to t$ delivers $\kB\ln(W_{ts}/W_{st})=2\kB\,\bg\cdot\be_b$ to the medium, so the medium entropy is $S_{\rm m}(t)=2\kB\,\bg\cdot\bm\xi(t)=2\kB\,\bg\cdot[\bm x(t)-\bm x(0)]+\kB\sum_kq_kN_k(t)$. The position is bounded, so the long-time statistics of $\bm\xi$ and of $S_{\rm m}/\kB$ are those of the winding numbers. In particular, their scaled cumulant generating functions are those of $\sum_k\bb_kN_k$ and $\sum_kq_kN_k$. For one dislocation $\mathbf V=\bb I$ exactly, at any bias.

\emph{Linear response, Eq.~\eqref{eq:mobility}.} From Sec.~S1, $J=\Gamma\rho H+O(g^2)$ with $H=\sum_fs_f\,\partial f$ and $s=\sum_lq_l\,G(\cdot,c_l)$. Hence $I_k=\Gamma\rho\sum_lG(c_k,c_l)\,q_l+O(g^2)$ and $\mathbf V=M\bg+O(g^2)$. $G$ is the inverse of the dual Laplacian with the outer face grounded, so it is symmetric and positive definite. Therefore $M=2\Gamma\rho\,BGB^{\mathsf T}$, with $B$ the $2\times n$ matrix of Burgers vectors, is symmetric and positive semidefinite, with rank equal to the rank of $B$. Because $\sigma=2\kB\,\bg\cdot\mathbf V$, the symmetry of $M$ is Onsager reciprocity for the flux $\mathbf V$. Contracting $\mathbf V=M\bg$ with $2\kB\bg$ returns Eq.~\eqref{eq:coulomb}.

\emph{Transverse dislocations.} If $\bg\cdot\bb_k=0$ for every $k$, Eq.~\eqref{eq:Slabel} gives $\bg\cdot\be_b=\bg\cdot(\dd\bm x)_b$ on every bond, so $W_{ts}/W_{st}=e^{2\bg\cdot(\bm x_t-\bm x_s)}$. Detailed balance then holds with $\pi\propto e^{2\bg\cdot\bm x}$, and $\Pi^{-1/2}W\Pi^{1/2}$ is symmetric. The spectrum is real. If $u_n$ is an eigenvector of the symmetric matrix, the corresponding right eigenvector of $W$ is $\Pi^{1/2}u_n$. The stationary distribution increases in the direction of the bias.

\emph{Numerical checks.} Lattices have $L\times L$ sites $(x,y)$, $0\le x,y\le L-1$, before removal. Column $(x_0,y_0)$ removes the sites $(x_0,y>y_0)$, giving $\bb=\hat x$. Row $(x_1,y_1)$ removes $(x>x_1,y_1)$, giving $\bb=-\hat y$. Rates are per walker, in units of $\Gamma$.

(i) Identity and parallelism. For $L=24$ and column $(12,11)$, we used seven bias directions between $0^\circ$ and $160^\circ$ from $\bb$ and $|\bg|=0.05$, $0.2$, $0.4$. The residuals $|V_\perp|/|V_\parallel|$, $|V_\parallel-I|/|V_\parallel|$ and $|\sigma-2\bg\cdot\mathbf V|/\sigma$ are below $10^{-8}$ in double precision. Dense $60$-digit solutions on the $10\times10$ lattice of Fig.~\ref{fig:expt} [column $(5,4)$], for $|\bg|=1.2$, $1.75$ and $2.04$, give residuals below $10^{-50}$. The same code reproduces $I=1.006\times10^{-3}\,\Gamma$ for that lattice at $g=0.315$.

(ii) Mobility. For $L=32$ with column $(10,18)$ and row $(20,10)$, central differences ($\epsilon=10^{-4}$) give
\begin{equation*}
\frac{M}{2\Gamma\rho}=\begin{pmatrix}0.6189&-0.0679\\-0.0679&0.6125\end{pmatrix},
\end{equation*}
that is, $G(c_1,c_1)=0.6189$, $G(c_2,c_2)=0.6125$ and $G(c_1,c_2)=0.0679$. An independent linear-response calculation, projecting a unit-charge connection onto the cycle space, gives the same four entries. The asymmetry $|M_{xy}-M_{yx}|$ is below $10^{-7}$ relative to $M_{xy}$. The form $2\bg\cdot M\bg$ reproduces the exact $\sigma$ to $1\times10^{-3}$ at $|\bg|=3.6\times10^{-4}$ and to $1\times10^{-4}$ at $|\bg|=3.6\times10^{-5}$, decreasing linearly in $|\bg|$ as the $O(g^3)$ remainder of Eq.~\eqref{eq:coulomb} requires. With the column dislocation alone, $M_{xy}$, $M_{yx}$ and $M_{yy}$ are below $10^{-7}M_{xx}$.

(iii) Cost of the cross term. Take the bias along $\bb_1$ ($\bg=0.01\,\hat x$) on the same lattice. The tilted generator gives winding currents $I_1=1.09\times10^{-5}$ and $I_2=1.31\times10^{-6}$, equal to the stationary values, and diffusion coefficients $D_1=5.46\times10^{-4}$ and $D_2=6.60\times10^{-4}$. Since the run time scales as $D/(\varepsilon^2I^2)$, the transverse drift needs $(D_2/I_2^2)/(D_1/I_1^2)\simeq84$ times the run time of the longitudinal one at equal relative precision $\varepsilon$.

(iv) Spectra. For $L=16$ and column $(8,7)$ with $\bg=0.4\,\hat y\perp\bb$, we find $\sigma<10^{-14}\kB\Gamma$, $\pi=e^{2gy}/Z$ to $5\times10^{-16}$, and every eigenvalue real. For $\bg=0.4\,\hat x$, $\max|\mathrm{Im}\,\lambda|=0.023\,\Gamma$ and $\sigma=3.3\times10^{-5}\kB\Gamma$. We scanned $L=11$, $12$ and $16$ [column $(\lfloor L/2\rfloor,\lfloor L/2\rfloor-1)$], $|\bg|=0.01$, $0.1$, $0.4$ and $1$, and angles of $0^\circ$ and $45^\circ$ between $\bg$ and $\bb$. The spectrum was complex in every case except $|\bg|=0.01$ at $45^\circ$ for $L=11$ and $12$. There it is real to machine precision, while $\sigma=8.0\times10^{-7}\kB\Gamma$ for $L=11$.

Eigenvalues were computed after the similarity transformation $W\to e^{-\bg\cdot\bm x}We^{\bg\cdot\bm x}$, which leaves them unchanged and improves conditioning; ``real'' means $\max|\mathrm{Im}\,\lambda|$ is exactly zero in double precision. The script \texttt{crystal\_drift\_checks.py} reproduces every number in this section.

\end{document}